\documentclass [a4paper,11pt]{amsart}
\usepackage{amsmath,amssymb,amscd,mathrsfs}
\usepackage{enumerate}
\usepackage{epsfig}
\usepackage{subdepth}
\usepackage{scalerel,stackengine}
\usepackage{xcolor}
\usepackage{a4wide}
\usepackage{tikz}
\usetikzlibrary{graphs,arrows,shapes,calc}

\tikzset{every picture/.style={line width=0.75pt}}
\allowdisplaybreaks
 \stackMath
\newcommand\reallywidehat[1]{%
\savestack{\tmpbox}{\stretchto{%
  \scaleto{%
    \scalerel*[\widthof{\ensuremath{#1}}]{\kern-.6pt\bigwedge\kern-.6pt}%
    {\rule[-\textheight/2]{1ex}{\textheight}}
  }{\textheight}%
}{0.5ex}}%
\stackon[1pt]{#1}{\tmpbox}%
}

\newcommand\reallywidecheck[1]{%
\savestack{\tmpbox}{\stretchto{%
  \scaleto{%
    \scalerel*[\widthof{\ensuremath{#1}}]{\kern-.6pt\bigwedge\kern-.6pt}%
    {\rule[-\textheight/2]{1ex}{\textheight}}
  }{\textheight}%
}{0.5ex}}%
\stackon[1pt]{#1}{\scalebox{-1}{\tmpbox}}%
}

\newcommand\reallywidetilde[1]{%
\savestack{\tmpbox}{\stretchto{%
  \scaleto{%
    \scalerel*[\widthof{\ensuremath{#1}}]{\sim}%
    {\rule[-\textheight/2]{1ex}{\textheight}}
  }{\textheight}%
}{0.5ex}}%
\stackon[1pt]{#1}{\tmpbox}%
}

\DeclareFontFamily{U}{mathx}{}
\DeclareFontShape{U}{mathx}{m}{n}{<-> mathx10}{}
\DeclareSymbolFont{mathx}{U}{mathx}{m}{n}
\DeclareMathAccent{\widecheck}{0}{mathx}{"71}

\newcommand{\myfrac}[2]{\frac{\raisebox{-2pt}{$#1$}}
	{\raisebox{0.5pt}{$#2$}}}
\newcommand{\ts}{\hspace{0.5pt}}
\newcommand{\exend}{\hfill$\Diamond$}

 \newcommand{\bs}[1]{\boldsymbol{#1}}

\numberwithin{equation}{section}

\renewcommand{\leq}{\leqslant}
\renewcommand{\geq}{\geqslant}

\newcommand{\supp}{\mbox{\rm supp}}

\newcommand{\RR}{{\mathbb R}}

\newcommand{\ZZ}{{\mathbb Z}}
\newcommand{\CC}{{\mathbb C}}

\newcommand{\NN}{\mathbb N}

\newcommand{\cM}{{\mathcal M}}
\newcommand{\cS}{{\mathcal S}}
\newcommand{\cA}{{\mathcal A}}
\newcommand{\cB}{{\mathcal B}}
\newcommand{\cH}{{\mathcal H}}

\newcommand{\vL}{\varLambda}
\newcommand{\ii}{\mathrm{i}}
\newcommand{\ee}{\mathrm{e}}

\newcommand{\dd}{\mbox{\rm d}}

\newcommand{\Cu}{C^{}_{\mathsf{u}}}
\newcommand{\Cc}{C^{}_{\mathsf{c}}}
\newcommand{\Ccinf}{C^{\infty}_{\mathsf{c}}}
\newcommand{\Cinf}{C^{\infty}}

\newcommand{\Minf}{\mathcal{M}^{\infty}}

\theoremstyle{plain}
\newtheorem{theorem}{Theorem}[section]
\newtheorem{lemma}[theorem]{Lemma}
\newtheorem{prop}[theorem]{Proposition}
\newtheorem{cor}[theorem]{Corollary}

\newtheorem*{thm*}{Theorem}
\newtheorem*{conj*}{Conjecture}

\theoremstyle{definition}
\newtheorem{example}[theorem]{Example}
\newtheorem{remark}[theorem]{Remark}
\newtheorem{definition}[theorem]{Definition}

\newcommand{\lb}{\text{\textlquill} }
\newcommand{\rb}{\text{\textrquill} }

\title[Diffraction of crystalline measures]{Diffraction of crystalline measures}
\author[J.~Maz\'a\v{c}]{Jan Maz\'{a}\v{c}}
\address{Department f\"{u}r Mathematik, Friedrich-Alexander-Universit\"{a}t Erlangen-N\"{u}rnberg, \newline 
\hspace*{\parindent} Cauerstraße 11, 91058 Erlangen, Germany}
\email{mazacj@math.fau.de}
\urladdr{https://sites.google.com/view/mazac-math}

\begin{document}

\begin{abstract}
We generalise the usual diffraction theory to the class of translation-bounded tempered distributions by adapting the approach via unitary representations by Lenz and Strungaru. We compare the abstractly defined autocorrelation with the averaging-based definition proposed by Strungaru and Terauds and show that, under certain conditions, they agree. Then, we apply the theory to the class of crystalline measures that are translation bounded as tempered distributions, and show that the naive way of thinking about their diffraction is justified and correct. 
\end{abstract}

\maketitle
\section{Introduction} 
Crystalline measures are pure-point tempered measures whose support is locally finite, and whose Fourier transform enjoys the same property. These measures were introduced by Meyer in \cite{Mey16}, and since then, they have been studied extensively by many authors, see, for example, \cite{AKM25,AMKV24,BST20,Fav16,KS20,LT25,LO15,LO17,OU20}, and \cite[Sec.~1]{MRS26} for setting them into a broader context.

Often, we will denote the support of a crystalline measure $\mu$ by~$\varLambda$ and by $S$ the support of its Fourier transform $\widehat{\mu}$. Thus, we can always write such measures as
\begin{equation}
\label{eq:crystalline}
\mu \, = \, \sum_{\lambda\in \varLambda} a_\lambda \ts \delta_\lambda \qquad \mbox{and} \qquad \widehat{\mu} \, = \, \sum_{s\in S} b_s \ts \delta_s \, ,
\end{equation}
with coefficients $a_\lambda, \, b_s \in \CC$. 

While the Fourier analysis of crystalline measures is somewhat trivial and essentially included in their definition, the diffraction analysis (or the signal analysis, or the generalised harmonic analysis due to Wiener) remains unclear and has not yet been studied extensively. 
 
Meyer claimed in \cite[page~12]{Mey17} that the diffraction measure of any crystalline measure of the form \eqref{eq:crystalline} exists and is given by 
\begin{equation}
    \label{eq:diff_crystalline}
    \sum_{s\in S} |b_s|^2 \ts \delta_s \, .
\end{equation}
In particular, the phase consistency property holds, that is, the diffraction intensities $|b_s|^2$ are squares of the (modulus of) the Fourier--Bohr coefficients $b_s$. Meyer claims it without proof and for objects, for which it is unknown whether or not the diffraction measure is well defined (and how it should be defined). Later, in \cite{Mey22}, he admits that this holds only for crystalline measures, which are translation bounded as measures. For this class, the result is not surprising, as the corresponding diffraction theory is well established today; see \cite{TAO,Hof}. And, since all such crystalline measures are strongly almost periodic measures, the phase consistency property holds, which leads to Meyer's claim. 

It has been recently shown that for crystalline measures, translation boundedness with respect to given test functions is equivalent to strong almost periodicity in an appropriate interpretation \cite{MRS26}. This observation, together with the recent reformulation of diffraction theory in terms of unitary representations, allows us to define and \emph{compute} the diffraction measure for crystalline measures that are translation bounded with respect to a given class of test functions. In particular, we obtain the conjectured diffraction measure. 

This approach has a major advantage over the standard approach: it elegantly avoids the autocorrelation measure, which is often a source of inconvenience when computing the diffraction. Nevertheless, we will address this issue and connect our results with the theory of diffraction for translation-bounded distributions by Strungaru and Terauds \cite{ST16}. 

The presence of any form of translation boundedness is the key ingredient that allows us to define the diffraction measure even for translation-unbounded measures, since the recent diffraction theory essentially works with uniformly continuous bounded functions. 

The paper is organised as follows. We first briefly summarise the basic results on crystalline measures, and then summarise the current diffraction theory via unitary representations. Then, we extend it to translation-bounded tempered distributions, provide a consistency check against the known theory, and apply it to crystalline measures. 

\section{Crystalline measures - Status quo}
We start with a brief definition of the main objects. First, we define \emph{Poisson measure} --- a~measure that gives rise to a Poisson-like summation formula for the test functions \cite{Mey18}.
\begin{definition}[Poisson measure]
Let $\mu$ be a tempered measure on $\RR^d$ such that both $\mu$ and its distributional Fourier transform $\widehat \mu$ are pure point measures. Then $\mu$ is called a \emph{Poisson measure}.
\end{definition}
A general Poisson measure and its Fourier transform have the form \eqref{eq:crystalline} again. When an additional condition is added on the supports $\varLambda$ and $S$, one ends up with \emph{crystalline measures}.

\begin{definition}[Crystalline measure]
    Assume that both the support $\vL$ of a Poisson measure~$\mu$, and the support $S$ of its Fourier transform $\widehat{\mu}$ are locally finite sets. Then $\mu$ is called a~\emph{crystalline measure}. 
\end{definition}
If both $\mu, \widehat{\mu}$ are slowly increasing measures (or, equivalently, $\mu$ and $\widehat{\mu}$ are strongly tempered in the sense of \cite{BS23}), we speak about \emph{Fourier quasicrystals}. The geometry of the support may influence this property, and it was a surprise that there exist Fourier quasicrystals with uniformly discrete support which is not periodic; for details, see \cite{KS20,OU20,LT25}. On the other hand, requiring both $\varLambda$ and $S$ to be uniformly discrete already forces the periodicity of both of them~\cite{LO15}. In many of these situations, the crystalline measure $\mu$ is a translation-bounded measure. Perhaps the most prominent example of a crystalline measure that is \emph{not} a translation-bounded measure is the following one, dating back to Guinand \cite{Guinand} and popularised by Meyer~\cite{Mey16}.

\begin{example}[Guinand's measure $\tau$]
\label{ex:Guinand}
Consider the measure
\[
\tau \, = \, \sum_{n=1}^{\infty} \chi(n) \ts \myfrac{r^{}_{3}(n)}{\sqrt{n}} \Big( \delta^{}_{\frac{\sqrt{n}}{2}} \ts - \ts  \delta^{}_{-\frac{\sqrt{n}}{2}}\Big)\ ,
\]
where the representation number $r_3(n)$ counts the number of different ways $n$ can be expressed as
a sum of three squares, and where $\chi(n)$ is defined by
\[\chi(n) \, = \, \begin{cases}
    -\frac{1}{2}, & \mbox{if} \ n\in \NN \setminus 4\NN,\\
    4, & \mbox{if} \ n\in 4\NN \setminus 16\NN,\\
    0,  & \mbox{if} \ n\in 16\NN.\\
\end{cases} 
\]
It follows from Guinand's work \cite{Guinand} that $\tau$ is a tempered distribution satisfying $\widehat{\tau} = -\ii \tau$. One can also show that $\tau$ is a translation-bounded tempered distribution, hence a strongly almost periodic tempered distribution \cite{MRS26}.
\exend
\end{example}

Translation boundedness of linear functionals with respect to a given family of test functions can be generally stated as follows. 
\begin{definition}
    A linear functional $T$ acting on a space of functions $F$ is \emph{translation bounded (with respect to $F$)}, if, for all functions $f\in F$,
    \begin{equation}
    \label{eq:convolution_def}
    (T\ast f)(t) \, = \, T(\tau_t f^{\dagger})\, = \, \langle \ts T, \tau_t f^{\dagger} \, \rangle 
    \end{equation}
    is bounded as a function of $t$. Here, $(\tau_t f)(x) = f(x-t)$ denotes the translation and $f^{\dagger}(x) = f(-x)$ denotes the reflection. We also set $\widetilde{f} = \overline{f^{\dagger}}.$
\end{definition}
In this work, we will speak about \emph{translation-bounded measures} (with $F=\Cc(G)$), and their space will be denoted by $\Minf(G)$. Also, we will use the notion of \emph{translation-bounded tempered distributions} $\cS'_{\infty}(G)$ with $F= \cS(G)$. 

Being translation bounded is a necessary prerequisite for having certain long-range ordering --- \emph{almost periodicity}. We refer the reader to \cite{LSS-short} for a brief summary of the role of almost periodicity in pure-point diffraction, and to \cite{LSS-long} for a detailed overview and further references.

\begin{definition}
    A translation-bounded measure $\mu \in \Minf(G)$ is \emph{strongly almost periodic}, if $\mu \ast \varphi$ is a Bohr almost periodic function for all $\varphi \in \Cc(G)$. 
\end{definition}
Analogously, one defines strong almost periodicity for translation-bounded tempered distributions. We will provide more details later in Section~\ref{sec:APandImpl}. 

A major open question regarding the (strong) almost periodicity of crystalline measures posed by Meyer was partially resolved by Favorov \cite{Fav24, Fav24b}, and, in \cite{MRS26}, it has recently been proven that being strongly almost periodic is characterised by translation boundedness. The result can be formulated as follows. 

\begin{theorem}[{\cite[Theorem~3.7]{MRS26}}]
\label{thm:sappois}
For any Poisson (and in particular, crystalline) measure~$\mu$, the following hold true.
\begin{itemize}
\item[(a)] $\mu$ is a~strongly almost periodic distribution if and only if $\mu$ is a translation-bounded distribution. 
\item[(b)] $\mu$ is a~strongly almost periodic tempered distribution if and only if $\mu$ is a translation-bounded tempered distribution. 
\item[(c)] $\mu$ is a~strongly almost periodic measure if and only if $\mu$ is a translation-bounded measure. \qed
\end{itemize} 
\end{theorem}

As already mentioned, this implies pure-point diffraction with phase consistency for any van Hove sequence for all crystalline measures that are translation-bounded \emph{measures}. All the desired properties then follow from the strong almost periodicity; see \cite{LSS-long} for details.

Below, we establish the same result for crystalline measures that are translation-bounded tempered distributions, and by that, we will be, for instance, able to compute the diffraction of the Guinand measure from Example \ref{ex:Guinand}. 

However, one should keep in mind that there still exist exotic crystalline measures which are not translation bounded, neither as tempered distributions, nor as distributions; see \cite{Fav24c, MRS26}. For those, the approach described below does not work. 

\section{Brief summary of the diffraction theory due to Lenz and Strungaru}
\label{sec:TB_measures}
The usual diffraction theory for translation-bounded measures uses the Fourier transform of the autocorrelation measure to derive the diffraction measure. In order to define the autocorrelation as volume-averaged convolution, one needs the notion of a suitable averaging sequence. 
\begin{definition}
Let $(A_n)_{n\in\NN}$ be a sequence of compact sets of positive measure in a locally compact abelian group $G$. We say that $\cA = (A_n)_{n\in\NN}$ is a \emph{van Hove sequence}, if
\[
\lim_{n\to \infty} \myfrac{\bigl|\partial^K(A_n)\bigr|}{|A_n|} \, = \, 0 \, ,
\]
where $|A_n|$ stands for the Haar measure of $A_n$,
\[
    \partial^K (A_n) \, = \, \bigl((K+A_n)\backslash A_n^\circ\bigr) \cup \bigl((-K + \overline{G \backslash A_n})\cap A_n\bigr) \, ,
\]
denotes the $K$-boundary of $A_n$, and $A_n^\circ$ denotes the interior of $A_n$. 
\end{definition}
\begin{remark}
    Every van Hove sequence $\cA$ is also a F\o lner sequence, meaning that for every non-empty compact set $K \subset G$, one has 
\[ \lim_{n\to\infty} \myfrac{\bigl|A_n \ts \triangle (K+A_n) \bigr|}{|A_n|} \, = \,  0\, ,\]
with $\triangle$ denoting the symmetric difference. \exend
\end{remark}

For $\mu \in \Minf(G)$, a translation-bounded (Radon) measure on a locally compact abelian group $G$, one first defines the autocorrelation measure $\gamma_\mu$ with respect to a given van Hove sequence $\cA$ by
\[\gamma_\mu \, = \, \lb \mu, \mu\rb_\cA \, . \]
Here, $\lb \cdot \ts , \ts \cdot \ts \rb_\cA$ stands for the \emph{reflected Eberlein convolution} as defined in \cite{LSS24}, which is for two measures $\mu, \nu \in \Minf(G)$ defined via 
\[ 
 \lb \mu, \nu\rb_\cA \, = \, \lim_{n\to \infty} \myfrac{1}{|A_n|} (\mu|_{A_n}) \ast \widetilde{(\nu|_{A_n})} \, ,
\]
provided the limit exists. Here, $\mu|_{A_n}$ denotes the restriction of $\mu$ on $A_n$ and $\widetilde{\mu}$ is the reflected version of $\mu$ defined for all $\varphi\in \Ccinf(G)$ by $\overline{\widetilde{\mu}(g)} = \mu(\Tilde{g})$. For more details and a discussion of under which conditions the limit exists, see \cite{LSS24}. 

Similarly, if $f,g$ are functions on $G$, one defines their reflected Eberlein convolution $\lb f, g\rb_\cA $ for all $t\in G$ by
\[ \lb f, g\rb_\cA (t) \, := \,  \lim_{n\to \infty} \myfrac{1}{|A_n|} \int_{A_n} f(s) \overline{g(s-t)} \dd s \, =\,  M_{\cA}(f\tau_t \overline{g}) \, ,
\]
provided the limit exists. Here, we also introduced the notation for the \emph{mean} $M_\cA$ along a~van Hove sequence $\cA$. Note that if $f,g$ are bounded and uniformly continuous, then so does $\lb f,g\rb_{\cA}$, see \cite[Cor.~3.16]{LSS24}. The result of the reflected Eberlein convolution is by construction \emph{always} a positive definite function.

The autocorrelation $\gamma_\mu$ is, by construction, a positive definite measure, and as such, it has its Fourier transform, which is a positive measure. The Fourier transform $\widehat{\gamma_\mu}$ is then called the \emph{diffraction measure}. The standard theory of diffraction of translation-bounded measures goes back to Hof \cite{Hof}, and we also refer to the standard monograph \cite{TAO} for further reading. 

Obviously, this approach relies heavily on the existence of the autocorrelation measure and its explicit form, which might be difficult to compute. Therefore, Lenz and Strungaru proposed an alternative approach avoiding the autocorrelation. Indeed, one assigns to each $\mu \in \Minf(G)$ a suitable Hilbert space, on which $G$ acts via a unitary representation such that its spectral measure is exactly $\widehat{\gamma_\mu}$. This is a particular instance of a more general idea called the \emph{generalised $\cA$-representations}, which was introduced in \cite[Sec.~1.4]{LSS-long}. In what follows, we briefly review the basics of the construction, and we refer the reader to \cite{LSS-long,LS24} for the details.

We fix the van Hove sequence $\cA$ from above, and we start by considering the following shift-invariant space
\[ 
\mathscr{H}_\mu \, := \, \mathrm{span}\{ \tau_t(\mu \ast \phi) \, : \, t\in G, \ \phi \in \Cc(G) \} \, = \, \mathrm{span}\{ \mu \ast \phi \, : \, \phi \in \Cc(G) \} \, .
\]
The equality holds as $\tau_t(\mu \ast \phi) = \mu \ast \tau_t\phi$, which follows directly from the definition. On $\mathscr{H}_\mu$, one can define an inner product for elements $\mu \ast \phi$, $\mu \ast \psi$ by 
\begin{equation} 
\label{eq:inner_product}
\langle \mu \ast \phi , \mu \ast \psi \rangle \, := \, M_{\cA} \bigl( (\mu \ast \phi) \cdot  \overline{(\mu \ast \psi)} \bigr) \, = \, \bigl(\gamma_\mu \ast \phi \ast \widetilde{\psi}\bigr)(0)
\end{equation}
and extend it to the entire space $\mathscr{H}_\mu$  by linearity. The mean is well-defined as the elements of $\mathscr{H}_\mu$ are bounded, uniformly continuous functions, and the resulting mapping satisfies all the properties of an inner product. Note that it is the existence of the mean which is crucial --- not the existence of the autocorrelation. Finally, we consider the completion of~$\mathscr{H}_\mu$ with respect to the norm induced by \eqref{eq:inner_product}. The resulting space is a Hilbert space and will be denoted $\cH_\mu$. We note that $\cH_\mu$ being a Hilbert space is equivalent with $N(\varphi) = \mu\ast \varphi$ being a~generalised $\cA$-representation with the domain $\Cc(G)$ \cite{LSS-long}. 

Now, we construct a unitary representation of $G$ acting on $\cH_\mu$. For that, we start by defining operator $T_t$ for each $t\in G$ acting on $\mathscr{H}_\mu$ via translations, that is, for the generating elements $\mu \ast \phi$ with $\phi \in \Cc(G)$, 
\[ T_t (\mu \ast \phi) \, = \, \mu \ast \tau_t\phi \, .\]
As the mean is translation-invariant, $\langle T_t f, T_t g\rangle = \langle f,g \rangle$ for all $f,g \in \mathscr{H}_\mu$. Then, we extend the action continuously to the entire space $\cH_\mu$ and obtain a strongly continuous unitary representation $T = \{ T_t \}_{t\in G}$ of an additive group $G$ on $\cH_\mu$. 

By the spectral theorem for unitary representations of LGACs, for every $f\in \cH_\mu$, there exists a unique positive finite measure $\rho_f$ on $\widehat{G}$ such that 
\[
\langle f, T_t f\rangle \, = \, \int_{\widehat{G}} \chi(t) \ts \dd \rho_f(\chi)
\]
holds for all $t\in G$. This result is a special case of a more general statement \cite[Thm.~4.9]{LS24} with the choice $M=\{ \mu \}$.

As $\cH_\mu$ is a Hilbert space, it is natural to try to find an isomorphism between it and a~certain $L^2$-space. This turns out to be the key ingredient relating the diffraction to the spectral measure $\rho_f$ constructed above. 

\begin{theorem}[{\cite[Thm.~5.1]{LS24}}]
There exists a unique unitary operator 
\[ 
   \Theta \, : \, \cH_\mu \, \longrightarrow \, L^2(\widehat{G},\widehat{\gamma_\mu}) \, ,
\]
such that the intertwining property 
\[
\Theta \circ T_t \,  = \, Z_t\circ \Theta \, ,
\]
holds. Here, $Z_t$ is the multiplication operator on $L^2(\widehat{G},\widehat{\gamma_\mu})$ acting by multiplication by a~character, that is, for all $t\in G$ and all $f \in L^2(\widehat{G},\widehat{\gamma_\mu})$, 
\[ 
(Z_t f)(\chi) \, = \, \chi(t) f(\chi)\, .
\]
\end{theorem}
\noindent The desired isometry is defined on a dense subspace $\mathscr{H}_\mu$, and it acts via the usual Fourier transformation on the test function 
\[ 
\Theta(\mu\ast\phi) \, := \, \widehat{\phi}\, ,
\]
and one extends it to the entire space $\cH_\mu$ in the standard way. Using the exact form together with the unitarity of $\Theta$, one obtains 
\[ 
\langle \mu \ast \phi , \mu \ast \psi \rangle_{\cH_\mu} \, = \, \bigl\langle \Theta(\mu \ast \phi) , \Theta(\mu \ast \psi) \bigr \rangle_{L^2(\widehat{G},\widehat{\gamma_\mu})} \, = \, \int_{\widehat{G}} \widehat{\phi}(\chi) \overline{\widehat{\psi}(\chi)} \, \dd \widehat{\gamma_\mu}(\chi) \, .
\]
In particular, the intertwining property allows us to derive  
\begin{equation}
    \label{eq:spectral_vs_diff}
    \rho_{\mu\ast \phi} \,  = \, \bigl| \widehat{\phi}\bigr|^2 \ts\widehat{\gamma_\mu} \, .
\end{equation}

\noindent In other words, the spectral measure $\rho_{\mu\ast\phi}$ is the diffraction measure $\widehat{\gamma_\mu}$ multiplied by density function $\bigl| \widehat{\phi}\bigr|^2$. One can also state the result in the following way. The spectral measure $\rho_f$ of any $f\in \cH_\mu$ is exactly the push-forward measure $| \Theta(f)|^2 \ts\widehat{\gamma_\mu}$.

The following discussion recalls several facts from \cite{LSS-long}, mostly facts captured in Lemmas 1.24 and 1.28 therein. One checks that the resulting diffraction measure is independent of the choice of $f\in \cH_\mu$. Indeed, restricting ourselves to functions of the form $\mu \ast \phi$ with $\phi \in \Cc(G)$, we obtain a powerful identity 
\begin{equation}
\label{eq:interwtining_Fourier}
\rho_{\mu\ast \phi} \bigl| \widehat{\psi}\bigr|^2 \, = \, \rho_{\mu\ast \psi} \bigl| \widehat{\phi}\bigr|^2 \, , 
\end{equation}
which holds for all $\phi, \psi \in \Cc(G)$. This identity leads to a definition of diffraction $\widehat{\gamma_\mu}$ via standard results \cite[Thm.~4.5]{BF75}.
Next, one rewrites the equation \eqref{eq:interwtining_Fourier} by considering the inverse Fourier transform of both sides. Assuming that the autocorrelation $\gamma_\mu$ exists, and equals $\lb \mu, \mu \rb_\cA$, we obtain, for all $\phi, \psi \in \Cc(G)$, 
\begin{align}
    \bigl|\widehat{\psi}\bigr|^2 \rho_{\mu\ast \phi}  & \, = \, \bigl|\widehat{\phi}\bigr|^2 \rho_{\mu\ast \psi} \, , \notag \\
    \gamma_\mu \ast \phi \ast \widetilde{\phi} \ast \psi \ast \widetilde{\psi} & \, =\, \gamma_\mu \ast \psi \ast \widetilde{\psi} \ast \phi \ast \widetilde{\phi}\, , \notag \\
    \lb \mu, \mu \rb_\cA \ast \phi \ast \widetilde{\phi} \ast \psi \ast \widetilde{\psi} & \, =\, \lb \mu, \mu \rb_\cA \ast \psi \ast \widetilde{\psi} \ast \phi \ast \widetilde{\phi}\, , \notag \\
    \label{eq:intertwining_real}
    \lb \mu\ast \phi, \mu \ast \phi \rb_\cA \ast \psi \ast \widetilde{\psi} & \, =\, \lb \mu\ast \psi , \mu\ast \psi \rb_\cA  \ast \phi \ast \widetilde{\phi}\, ,
\end{align}
where the last equality is due to \cite[Lemma~2.8]{LS24}. We emphasise once again that the existence of the autocorrelation is \emph{not} crucial for the construction. The crucial point is that $\lb \mu\ast \phi, \mu \ast \phi \rb_\cA$ is a continuous positive definite function for any $\phi \in \Cc(G)$ and, as such, it can be represented as a Fourier transform of a nonnegative finite measure as Bochner's theorem states.

As mentioned briefly in the introduction of \cite{LSS-long}, the role of $\Cc(G)$ is not essential. It can be replaced by any convolution algebra of continuous functions with additional properties concerning the integrability of the Fourier transforms. In particular, one can use the space $\Ccinf(G)$ or $\cS(G)$ as we do below. 

\section{Abstract diffraction theory for translation-bounded tempered distributions on $\RR^d$}
In this section, we develop the abstract diffraction theory for translation-bounded tempered distributions on $\RR^d$, and we connect it with the previous results by Strungaru and Terauds \cite{ST16}. Working with general LCAGs would still be possible (using the Bruhat--Schwartz functions $\cS(G)$), but as our aim is to develop diffraction theory for crystalline measures (which are defined on $\RR^d$), we stay in the Euclidean setting.

Recall that every tempered distribution $T \in \cS'(\RR^d)$ can be convolved with a test function $\varphi\in\cS(\RR^d)$, and the convolution is defined by~\eqref{eq:convolution_def}. 
The resulting function is always a smooth function and grows at most polynomially (at infinity) \cite[Thm.~2.3.20]{G14}. If the growth rate is restricted, we naturally arrive at the class of translation-bounded tempered distributions. 

\begin{definition}
A tempered distribution $T$ on $\RR^d$ is \emph{translation bounded}, if for any Schwarz function $\varphi \in \cS(\RR^d)$, 
\[\| T\ast \varphi \|_{\infty} \, < \, \infty \, . \]
The space of all translation-bounded tempered distributions will be denoted by $\cS'_{\infty}(\RR^d)$.
\end{definition}

We add equivalent characterisations of translation boundedness for tempered distributions, which can be found in \cite[Prop.~2.1]{ST16}. 

\begin{prop}[Characterisation of translation boundedness]
\label{prop:properties}
    Let $T\in \cS'(\RR^d)$. Then, the following are equivalent. 
    \begin{enumerate}
        \item[(i)] $T$ is translation-bounded tempered distribution, that is, $T\in \cS'_{\infty}(\RR^d)$.
        \item[(ii)] For all $\phi\in \cS(\RR^d)$, we have $T\ast \phi \in \Cu(\RR^d)$. 
        \item[(iii)] There exists $M,N \in \NN$ and $C_T>0$ such that for all $\phi\in\cS(\RR^d)$ 
        \begin{equation}
            \label{eq:T_transl_bounded}
            \| T\ast \phi \|_\infty \, \leqslant \, C_T \cdot \|\phi \|_{M,N} \, .
        \end{equation}
        Here, $\| \cdot \|_{M,N}$ denotes the corresponding seminorm on $\cS(\RR^d)$, that is 
        \[
        \pushQED{\qed}
        \|\phi \|_{M,N} \, = \, \sup_{\substack{|\alpha|\leqslant M \\ |\beta|\leqslant N}} \sup_{x\in \RR^d} \bigl| x^\alpha D^\beta \phi(x) \bigr| . \qedhere 
        \]
    \end{enumerate}
\end{prop}

Now, we pick any translation-bounded tempered distribution $T$ and a van Hove sequence~$\cB$ on $\RR^d$. The goal of what follows is to derive the diffraction measure of $T$ along a suitable subsequence of $\cB$. 
For that, first fix a countable set $\mathscr{D}\subseteq\Ccinf(\RR^d)$ which is dense in $\cS(\RR^d)$. 

\begin{lemma}
\label{lemma:existence_gamma}
    For any translation-bounded tempered distribution $T$ and any van Hove sequence~$\cB$ there exists a subsequence $\cA$ of the van Hove sequence $\cB$ such that 
    \[
    \gamma_{\varphi,T}(t) \, := \, \lb\,  T\ast \varphi, T\ast \varphi \rb_\cA (t) \, = \,  \lim_{n\to \infty} \myfrac{1}{|A_n|} \int_{A_n} (T\ast \varphi)(s) \, \overline{(T\ast \varphi)(s-t)} \, \dd s
    \]
    exists for all $\varphi \in \mathscr{D}$ and all $t\in \RR^d$. 
\end{lemma}
\begin{proof}
    The existence of such a subsequence is guaranteed for any single $\varphi \in \mathscr{D}$ by \cite[Cor.~3.3]{LS24}. The usual diagonalisation argument gives the desired subsequence $\cA$ as $\mathscr{D}$ is countable. 
\end{proof}

Now, the crucial step is to extend the existence of the function $\gamma_{f,T}$ to any $f\in \cS(\RR^d)$. The proof mostly uses translation-boundedness of $T$ and properties of reflected Eberlein convolution for $\Cu$-functions, which are all summarised in \cite{LSS24}.

\begin{prop}
    \label{prop:existence_gamma}
    Let $T\in \cS'_\infty (\RR^d)$ and let $\cA$ be the van Hove sequence from Lemma~\ref{lemma:existence_gamma}. Then, $\gamma_{\phi,T} \, = \, \lb\,  T\ast \phi, T\ast \phi \rb_\cA $ exists for all $\phi \in \cS(\RR^d)$. 
\end{prop}

\begin{proof}
    Let $\phi \in \cS(\RR^d)$ be arbitrary, but fixed. Further, by density of $\mathscr{D}$, we pick a sequence $\varphi_n\in\mathscr{D}$ such that 
    \[\lim_{n \to \infty} \varphi_n \, = \, \phi  \]
    in the Schwartz topology. This means that $\lim_{n\to \infty} \| \phi - \varphi_n \|_{M,N} =0$ for all $M,N$. In particular, this holds for the pair of integers from $(iii)$ of Proposition \ref{prop:properties}.

    Consider any $m,n>0$. Then, we have 
    \begin{align*}
        \bigl\|\gamma_{\varphi_m,T} - \gamma_{\varphi_n,T} \bigr\|_{\infty} & \, \leqslant \, \bigl\| \lb T\ast (\varphi_m - \varphi_n), T\ast \varphi_m \rb_\cA\bigr\|_\infty + \bigl\| \lb T\ast \varphi_n, T\ast (\varphi_m-\varphi_n) \rb_\cA\bigr\|_\infty \\[5pt]
        & \, \leqslant \, \bigl\| T\ast (\varphi_m - \varphi_n)\bigr\|_\infty \cdot \bigl\| T\ast \varphi_m \bigr\|_\infty \\
        & \qquad \qquad + \bigl\| T\ast (\varphi_m - \varphi_n)\bigr\|_\infty \cdot \bigl\| T\ast \varphi_n \bigr\|_\infty \, .
    \end{align*}
Here, we used 
\[ 
\left| \myfrac{1}{|A_n|} \int_{A_n} f(s) \overline{g(s-t)} \dd s \right| \, \leqslant \, \|  f \|_\infty \|  g \|_\infty \, ,
\]
which yields $\bigl\| \lb f,g, \rb_\cA \bigr\|_\infty \leqslant \|  f \|_\infty \|  g \|_\infty $. Using the translation-boundedness of $T$, that is $\| T\ast f \|_\infty \leqslant C_T \| f \|_{M,N}$, we obtain the estimate 
\[
 \bigl\|\gamma_{\varphi_m,T} - \gamma_{\varphi_n,T} \bigr\|_{\infty} \, \leqslant \, c \ts \| \varphi_m - \varphi_n \|_{M,N} \, ,
\]
with some positive constant $c$. This shows that $\bigl(\gamma_{\varphi_n,T} \bigr)_{n\in \NN}$ is a Cauchy sequence in $L^{\infty}(\RR^d)$. The completeness of $L^{\infty}(\RR^d)$ implies the existence of a limiting function, and a standard $\frac{\varepsilon}{3}$-argument shows that the limiting function is  $\gamma_{\phi,T}$, as desired. 
\end{proof}

\noindent Our proof shows the following simple corollary.
\begin{cor}
The mapping 
    \[ \cS(\RR^d) \, \longrightarrow \, \Cu(\RR^d)\ : \ \phi \, \longmapsto \, T\ast \phi \]
    is continuous with respect to the topology of the Schwartz space. \qed
\end{cor}

\begin{remark}
\label{rem:gamma}
\begin{itemize}
    \item[(i)]  The function $\gamma_{\phi,T}$ is per construction a continuous, positive definite function on $\RR^d$ for any $\phi \in \cS(\RR^d)$. As such, its Fourier transform is a positive finite measure $\sigma_\phi$ as follows from Bochner's theorem. 
    \item[(ii)] If one decides to work with van Hove nets instead of van Hove sequences, the whole picture simplifies as one can omit the step with a dense set of functions and the approximation. In case of \/$\RR^d$ (and, in general, any locally compact Abelian group $G$), there exists a universal van Hove net $\cA$ such that $\lb f, g\rb_{\cA}$ exists for all $f,g\in L^{\infty}(\RR^d)$ along this net, and further, any van Hove net $\cB$ has a subnet with such a property \cite[Thm.~3.1]{LS24}. For more details and discussion under which conditions the net becomes a sequence, see \cite[Sec.~3]{LS24}. \exend
\end{itemize}
\end{remark}

In order to mimic the approach outlined in Section~\ref{sec:TB_measures}, we need to be able to define a certain positive measure $\sigma_T$ and relate it to the family of  measures $\{\sigma_\phi \, : \, \phi \in \cS(\RR^d)\}$. To do so, we need the intertwining property for our functions $\gamma_{\phi,T}$.

\begin{prop}[Intertwining property]
\label{prop:intertwining}
   Under the assumptions of Proposition~\ref{prop:existence_gamma}, one has for all $\phi, \psi \in \cS(\RR^d)$
   \[ \gamma_{\psi\ast \phi,T} \, = \, \gamma_{\psi, T} \ast \phi \ast \widetilde{\phi} \, .\]
   In particular, one has
   \begin{equation}
    \label{eq:intertwining}
    \gamma_{\phi,T} \ast \psi \ast \widetilde{\psi} \, = \, \gamma_{\psi,T} \ast \phi \ast \widetilde{\phi} \, .
    \end{equation}
\end{prop}
\begin{proof}
    The proof is either a standard computation employing the van Hove property of $\cA$, or one can employ the translation boundedness and the properties of $T\ast f$ as follows. 
    Fix $\phi,\psi\in\cS(\RR^d)$. Clearly, both $T\ast \phi$ and $T\ast \psi$ exist and belong to $\Cu(\RR^d)\subseteq \cM^{\infty}(\RR^d)$ (as we can interpret them as Radon--Nikodym densities). Using \cite[Lem.~2.8]{LS24}, we have that $\lb T\ast \phi \ast\psi , T\ast \phi \ast\psi \rb_\cA$ exists and 
    \[\lb T\ast \phi \ast\psi , T\ast \phi \ast\psi \rb_\cA \, = \, \lb T\ast \phi  , T\ast \phi \rb_\cA \ast \psi \ast \widetilde{\psi} \, . \]
    Analogously, 
    \[\lb T\ast \psi \ast\phi , T\ast \psi \ast\phi \rb_\cA \, = \, \lb T\ast \psi  , T\ast \psi \rb_\cA \ast \phi \ast \widetilde{\phi} \, . \]
    As the convolution is commutative, we have  
    \[ 
    (T\ast \phi) \ast \psi \,=\, T\ast (\phi \ast \psi) \, = \,  T\ast (\psi \ast \phi) \, =\,  (T\ast \psi) \ast \phi,
    \]
    and the claim follows. 
\end{proof}

\begin{cor}[Existence of diffraction measure]
\label{cor:diff_measure_exists}
    Under the assumptions of Proposition~$\ref{prop:existence_gamma}$, there exists a (strongly) tempered positive measure $\sigma_T$ such that for all $\phi\in \cS(\RR^d)$
    \[ \reallywidehat{\gamma_{\phi,T}} \, = \, \sigma_\phi \, = \, |\widehat{\phi}|^2 \sigma_T \, .\]
\end{cor}
\begin{proof}
    As mentioned in Remark~\ref{rem:gamma}, the first equality is due to Bochner and the fact that $\gamma_{\phi,T}$ is a positive definite function for any $\phi\in \cS(\RR^d)$. 
    
    Using the intertwining property \eqref{eq:intertwining} and taking its Fourier transform yields 
    \[ \sigma_{\psi\ast\phi} \, = \, \bigl| \widehat{\phi} \bigr|^2 \sigma_\psi \, = \, \bigl| \widehat{\psi} \bigr|^2 \sigma_\phi \, .\]
     Under such conditions, we can apply standard results \cite[Thm.~4.5]{BF75} that guarantee the existence of a positive measure $\sigma_T$ such that $\sigma_\phi \, = \, |\widehat{\phi}|^2 \sigma_T$ holds for all $\phi \in \cS(\RR^d)$. Moreover, we also have $| \widehat{\phi} |^2 \in L^1(\sigma_T)$. Using the usual polarisation identities, we conclude that $\widehat{\phi}\overline{\widehat{\psi}} \in L^1(\sigma_T)$ for all $\phi, \psi \in \cS(\RR^d)$. Since every Schwartz function can be written as a pointwise product of two Schwartz functions (or a convolution of their Fourier transforms)\footnote{If one works with distributions, that is with $\Ccinf(\RR^d)$ as test functions, one has to deal with a slight difficulty (classically called the \emph{Ehrenpreis factorisation problem}) as $\Ccinf(\RR^d) \ast \Ccinf(\RR^d) = \Ccinf(\RR^d)$ only for $d=1$, see \cite{Yul99} for more details.} \cite{PV78,Voi84}, and as the Fourier transform is an isomorphism of $\cS(\RR^d)$, we conclude that 
    \[ \varphi \, \in \, L^1(\sigma_T)\]
    holds for all $\varphi\in \cS(\RR^d)$. This shows that $\sigma_T$ is tempered; since $\sigma_T$ is positive, this coincides with strong temperedness \cite{BS23}. 
\end{proof}

If the studied tempered distribution is also a translation-bounded measure, the resulting diffraction measure coincides with the one constructed in the previous section, which is the usual diffraction. This justifies the following terminology. 

\begin{definition}
Given a translation-bounded tempered distribution $T\in\cS'_\infty(\RR^d)$ and a van Hove sequence $\cA$ such that Lemma \ref{lemma:existence_gamma} holds, we call the measure $\sigma_T$ the \emph{diffraction measure} of a translation-bounded tempered distribution $T$ with respect to the van Hove sequence $\cA$. 
\end{definition}

As we have established earlier, if the diffraction measure $\sigma_T$ exists, it is always a strongly tempered measure. Therefore, it is a very natural question to ask under which conditions is $\gamma_T$ also a measure. It is quite remarkable to ask this question, as historically, it was the other way around. We admit that we do not have an answer to this question, aside from the usual conditions for Fourier transformability of measures in the sense of Argabright and de~Lamadrid~\cite{ARMA1}. Nevertheless, if $\sigma_T$ belongs to the class $\mathcal{SM}(\RR^d)$, that is, $\sigma_T$ is a~Fourier-transformable measure in the strongly tempered sense, then its Fourier transform $\gamma_T$, the \emph{autocorrelation}, (which we further study in Subsection~\ref{sub:autocor}) is also a strongly tempered measure \cite{KS26}.

We can, however, show what excludes the autocorrelation from being a measure. For that, we need the following result. 

\begin{lemma}
    Let $\gamma$ be a positive definite tempered measure on $\RR^d$. Then, $\widehat{\gamma}$ is a translation-bounded measure.  
\end{lemma}
\begin{proof}
    Fix $K \subset \RR^d$ a compact set. Pick any $\phi \in \Ccinf(\RR^d)$ such that $\widehat{\phi} \geqslant \bs{1}_K$. Here, $\bs{1}_K$ denotes the characteristic function of $K$.  Then, for any $t\in\RR^d$, we have 
    \[
    \widehat{\gamma} (t-K) \, \leqslant \, \widehat{\gamma} \ast \widehat{\phi}(t) \, = \, \reallywidehat{\gamma \phi}(t) \, < \, \infty \, . 
    \]
    The bound is uniform in $t$ as $\gamma\phi$ is a finite measure, whence its Fourier transform is a bounded function. Since $\gamma$ is positive definite, $\widehat{\gamma}$ is positive, which bounds the total variation of $\widehat{\gamma}$ and shows translation boundedness. 
\end{proof}

The converse is not true, as we demonstrate with the following construction. 
\begin{example}
    Let $\vL\subset \RR^d$ be any Delone set. Then, $\delta_\vL$ is a translation-bounded tempered measure. Set $S:=\widehat{\delta_{-\vL}}$ (in the sense of tempered distributions), which exists and is a positive definite tempered distribution with $\widehat{S} = \delta_\vL$. 

    If one picks $\vL$ to be, for example, the one-dimensional Fibonacci model set \cite[Ex.~7.3]{TAO}, then $S$ is not a measure even though $\widehat{S}$ is a translation-bounded measure.  \exend
\end{example}

We rephrase the previous lemma as a simple criterion for excluding the autocorrelation from being a measure. 

\begin{prop}[Measure excluding criterion]
\label{prop:AC_measure}
    Let the diffraction measure be translation-unbounded. Then, the autocorrelation is not a measure. \qed
\end{prop}

\subsection{Autocorrelation problem}
\label{sub:autocor}
Since $\sigma_T$ is a strongly tempered measure, it also defines a tempered distribution, and we can consider its (inverse) Fourier transform in the sense of tempered distributions, which is again a tempered distribution but need not be a measure, as mentioned above. 

\begin{definition}
    The tempered distribution $\gamma_T := \widecheck{\sigma_T}$ is called the \emph{autocorrelation distribution} of a tempered distribution $T$ with respect to the van Hove sequence $\cA$.
\end{definition}

Having this notation, we can write for all $\phi \in \cS(\RR^d)$
\[ \gamma_{\phi, T} \, = \, \lb T\ast \phi, T\ast \phi \rb_\cA \, = \, \gamma_T \ast \phi \ast \widetilde{\phi} \, , \]
in complete analogy with the standard diffraction theory for translation-bounded measures.

In what follows, we show that, under suitable assumptions, the autocorrelation distribution coincides with the one introduced by Strungaru and Terauds in \cite{ST16}. Their approach mimics the standard one and defines the autocorrelation directly as a certain volume-averaged convolution. We briefly recall the basic notions needed. 

\begin{definition}
    A continuous linear functional on the space of all smooth functions $\Cinf(\RR^d)$ is called a \emph{distribution with compact support}. The space of all distributions with compact support is denoted $\mathcal{E}'(\RR^d)$. 
\end{definition}
Clearly, every distribution with compact support is a tempered distribution. Moreover, it is a standard result that for all $u\in \mathcal{E}'(\RR^d)$ and all $\phi \in \cS(\RR^d)$, the convolution $u \ast \phi$ is a~Schwartz function. Note also that if $u\in\mathcal{E}'(\RR^d)$, then $\widehat{u} \in \Cinf(\RR^d)$. In fact, it is a restriction of an entire function, as follows from Paley--Wiener theorem \cite[Thm.~7.3.1]{Hor03}.

For distributions with compact support, one can define their convolution (which is \emph{not} possible for two arbitrary tempered distributions) as follows. 

\begin{definition}
    Let $u,v \in \mathcal{E}'(\RR^d)$. Then $u\ast v$ is the unique distribution satisfying 
    \[ (u\ast v) \ast \varphi \, = \, u \ast (v\ast \varphi)\]
    for all $\varphi \in \Ccinf(\RR^d)$. 
\end{definition}

\begin{remark}
\begin{itemize}
    \item[(i)] We note that the convolution might also be defined via a tensor product of distributions 
    \[\langle u\ast v, \varphi \rangle \, = \, \langle u\otimes v, \varphi \circ \iota \, \rangle\, , \]
    where $\iota:\RR^d \times \RR^d \longrightarrow \RR^d$ is defined by $\iota(x,y) = x+y$. 
    \item[(ii)] The definition can be extended to the case where $u \in \mathcal{E}'(\RR^d)$ and $v\in \cS'(\RR^d)$. 
    \item[(iii)] If $T\in\cS'_{\infty}(\RR^d)$ and $u \in \mathcal{E}'(\RR^d)$, then the diffraction measure $\reallywidehat{\gamma_{T\ast u}}$ satisfies
    \[\reallywidehat{\gamma_{T\ast u}} \,=\, |\widehat{u}|^2 \widehat{\gamma_T} \, . 
    \]
    In particular, if $D_0 \in \mathcal{E}'(\RR^d)$ is the derivative operator  defined via $D_{i,0}(\varphi) = \partial_i\varphi(0)$ for all $\varphi$, then, for any $T\in\cS'_{\infty}(\RR^d)$, we have $T\ast D_{i,0} = \partial_i T$ and for the diffraction, one easily obtains \[\reallywidehat{\gamma_{\partial_i T}} \,=\, 4\pi^2|x_i|^2 \widehat{\gamma_T} \, , 
    \]
    which provides an easy way of obtaining certain results, which were previously derived in \cite{ST16}.
    \exend
\end{itemize}
\end{remark}

We now define the autocorrelation following \cite{ST16} as the volume-averaged limit. 
\begin{definition}
    Let $\cA$ be a van Hove sequence and let $h_n\in \Ccinf(\RR^d)$ be such that 
    \begin{equation}
        \label{eq:approx_vH_family}
        \mathbf{1}_{A_n} \, \leq \, h_n \, \leq \, \mathbf{1}_{\overline{A_{n+1}}} \, . 
    \end{equation}
    Here, $\mathbf{1}_{X}$ denotes the characteristic function of $X$. The sequence $\{h_n\}_{n\in\NN}$ is called \emph{(smooth) approximate van Hove sequence}. 
    Let further $T\in \cS'_\infty(\RR^d)$ and consider $h_nT\in\mathcal{E}'(\RR^d)$ defined via 
    \[ (h_nT)(f) \, = \, T(h_n f) \quad \mbox{for \ all } f\in \Cinf(\RR^d)\, .   \]
    Then, if the following limit 
    \[
    \varsigma_T \, = \, \lim_{n\to \infty} \myfrac{1}{\|h_n\|_1} (h_nT) \ast \widetilde{(h_nT)}
    \]
    (in the weak-$*$ topology of distributions) exists, then it is called the \emph{autocorrelation} of $T$ with respect to $\cA$.
\end{definition}

    Our general notion of a smooth approximate van Hove sequence slightly differs from the notion of \emph{smooth approximate van Hove family} introduced in \cite{ST16}; however, it is a minor difference, and both ideas are essentially the same.

    If the autocorrelation $\varsigma_T$ exists, it is always a distribution. But it is unclear under which conditions $ \varsigma_T$ is a tempered distribution, and it is also unclear whether or not $\varsigma_T$ exists for all $T\in \cS'_\infty(\RR^d)$, see the discussion in \cite{ST16}. 
    On the other hand, if $\varsigma_T$ exists, then it is independent of the choice of smooth approximate van Hove sequence, provided the sequence satisfies condition~\eqref{eq:approx_vH_family}. 

    Next, we will argue that under suitable stronger conditions, the autocorrelation distribution $\gamma_T$ coincides with the autocorrelation $\varsigma_T$. For that, we will have to restrict ourselves to a~particular class of approximate van Hove sequences, and further, we show the equality under certain convergence conditions. 

In what follows, we will use the following observation, which holds for the compactly supported distributions and their convolution. 
\begin{lemma}
    Let $u,v\in\mathcal{E}'(\RR^d)$. Then, for all $\phi,\psi \in \cS(\RR^d)$, one has 
    \[ (u\ast v) \ast (\phi\ast \psi) \, = \, (u\ast \phi) \ast (v\ast \psi) \, .\]
\end{lemma}
\begin{proof}
    As $u,v\in\mathcal{E}'(\RR^d)$, we have $\widehat{u}, \widehat{v} \in \Cinf(\RR^d)$. Thus, all Fourier transforms are functions, and we can exchange them
    \[ 
    \reallywidehat{(u\ast v) \ast (\phi\ast \psi)} \,  = \, (\widehat{u}\ts \widehat{v})(\widehat{\phi} \ts \widehat{\psi}) \, = \, (\widehat{u}\ts \widehat{\phi})(\widehat{v} \ts \widehat{\psi}) \, ,
    \]
    and the inverse gives the claim.
\end{proof}
Using this lemma, we observe that for all $\phi \in \cS(\RR^d)$, we have 
\[ \bigl( (h_nT)\ast \phi\bigr) \ast \reallywidetilde{\bigl((h_nT)\ast \phi\bigr)} \, = \, \bigl((h_nT)\ast \phi\bigr) \ast \reallywidetilde{(h_nT)} \ast \widetilde{\phi} \, = \, \bigl((h_nT)\ast \reallywidetilde{(h_nT)}\bigr) \ast (\phi \ast \widetilde{\phi}) \, .  \]
Moreover, to establish existence of the autocorrelation, it suffices to consider not the function $\bigl((h_nT)\ast \reallywidetilde{(h_nT)}\bigr) \ast (\phi \ast \psi)$ at every point, but only its value at zero. Therefore, we will mostly work with $\bigl((h_nT)\ast \reallywidetilde{(h_nT)}\bigr) \ast (\phi \ast \psi)(0) = \bigl((h_nT)\ast \reallywidetilde{(h_nT)}\bigr) (\phi \ast \psi)$.

First of all, we demonstrate that the definition of the approximate van Hove sequence is not sufficient for our purposes by showing that there exists a tempered distribution and a van Hove sequence such that the approximants diverge, and we show that this happens already in one dimension. 

From now on, we restrict ourselves to one dimension.

\begin{example}
    Let $D_x$ be the derivative operator, that is, for all test functions $\varphi \in \cS(\RR)$, one has $D_x(\varphi) = \varphi'(x)$. Clearly, $D_x\in \cS'_\infty(\RR)$ for all $x\in \RR$, and, if we set 
    \[
    T\, = \, D_0 + \sum_{n\in\ZZ\setminus\{0\}} D_{n+\frac{1}{2n}}\,
    \]
    we still have $T\in\cS'_\infty(\RR)$. We pick a smooth approximate van Hove sequence 
    \[ 
    h_n \, = \, \bs{1}_{\left[-n-\frac{1}{4},n+\frac{1}{4}\right]} \ast \phi_n \,  ,
    \]
    where $\phi_n$ is an approximate identity in $\Ccinf(\RR)$ supported inside $[-\tfrac{1}{4},\tfrac{1}{4}]$. We can pick any $\phi\in\Ccinf(\RR)$ with $\supp \, (\phi) \subseteq [-1,1]$, $\int \phi = 1$ and a sequence $\varepsilon_n\to 0$, $0< \varepsilon_n\leqslant \tfrac{1}{4}$, and set $\phi_n(x):= \varepsilon_n^{-1} \phi(\varepsilon_n^{-1} x)$. In that case, we have $\supp \,(\phi_n) \subseteq [-\varepsilon_n,\varepsilon_n]$, and, most importantly, 
    \[
    \|\phi_n'\|_{\infty} \, = \,\myfrac{1}{\varepsilon_n^2} \|\phi\|_\infty
    \]
    holds for all $n\in\NN$. 

    Now, consider any test function $\varphi \in \Ccinf(\RR)$. Then, we have 
    \[
    \bigl((h_nT)\ast \reallywidetilde{(h_nT)}\bigr)  (\varphi \ast \widetilde{\varphi})(0) = \int_\RR \bigl| (h_nT)\ast\varphi (x)\bigr|^2 \dd x \, .
    \]
    A short computation shows that 
    \begin{align*}
        (h_nT)\ast\varphi (x) &\, =\, -\sum_{\substack{m\in\ZZ \\ \left|m+\frac{1}{2m}\right| \leqslant n-\frac{1}{4}} }\varphi'\bigl(t-m-\tfrac{1}{2m}\bigr)\\
        & \, +\, h'_n\bigl(n+\tfrac{1}{2n}\bigr)\varphi\bigl(x-n-\tfrac{1}{2n}\bigr) -  h_n\bigl(n+\tfrac{1}{2n}\bigr)\varphi'\bigl(x-n-\tfrac{1}{2n}\bigr)\\
        & \, +\, h'_n\bigl(-n-\tfrac{1}{2n}\bigr)\varphi\bigl(x+n+\tfrac{1}{2n}\bigr) -  h_n\bigl(-n-\tfrac{1}{2n}\bigr)\varphi'\bigl(x+n+\tfrac{1}{2n}\bigr)\, .
    \end{align*}
We see that the value is given by the $2n+1$ terms and the boundary ones. We can, by our choice of $\varepsilon_n$ make the boundary terms grow sufficiently fast (pick, for example, $\varepsilon_n \leqslant n^{-1}$), and even after dividing by $2n$, the expression will diverge. 
\exend
\end{example}

This necessarily leads to the stronger notion of an approximate van Hove sequence.
\begin{definition}
    Let $\{h_n\}_{n\in\NN}$ be a smooth approximate van Hove sequence in $\RR$. We say that $\{h_n\}_{n\in\NN}$ is of bounded derivatives, if for all $m$ there exists $C_m$ such that 
    \[ 
    \bigl\| \partial^m h_n \bigr\| \, \leqslant \, C_m 
    \]
    holds for all $n$. 
\end{definition}

We show that if a van Hove sequence $\cA$ consists of intervals, an approximate van Hove sequence of bounded derivatives always exists. To do so, we start with the following lemma. 
\begin{lemma}
\label{lem:psi_existence}
    There exists a function $\psi \in\Ccinf(\RR)$ with $\supp \, \psi \subseteq [-1,1]$ and $\delta_\ZZ \ast \psi (x) = 1$ for all $x\in \RR$. 
\end{lemma}
\begin{proof}
    Set $\widetilde{\psi}(x) = \bs{1}_{\left[-\frac{1}{2},\frac{1}{2}\right)}(x)$. Then, $\delta_\ZZ \ast \widetilde{\psi} \equiv 1$ holds trivially. Let $\xi \in \Ccinf(\RR)$ be any positive mollifier with support inside $[-\tfrac{1}{2},\tfrac{1}{2}]$ with $\|\xi\|_1= 1$. Set $\psi = \widetilde{\psi} \ast \xi$. Then, 
    \[ 
    \delta_\ZZ \ast \psi(x) \, = \, \delta_\ZZ  \ast \widetilde{\psi} \ast \xi(x) \, = \, 1\ast \xi(x) \, = \, \int_\RR \xi (x) \ts \dd x \,=\, 1\, ,
    \]
    which gives the claim.
\end{proof}

\begin{remark}
    There are explicit constructions of $\psi$ such as the following one; see Wikipedia for further references. Let 
    \[ 
    g(t) \, = \, \begin{cases}
        0, & t\leqslant 0\, , \\
        \ee^{-\frac{1}{t}} , & t>0 \, ,
    \end{cases}
    \]
    and set 
    \[ 
    \sigma(t) \, = \, \myfrac{g(t+1)}{g(t+1)+g(-t)}\, .
    \]
    Then,  
    \[ 
    \psi(x)\, := \, \begin{cases}
        1-\sigma(-1-x), & x\in [-1,0]\, ,\\
        \sigma(-x), & x\in [0,1]\, ,\\
        0, & \mbox{otherwise}\,,
    \end{cases}
    \]
    provides the desired function. \exend
\end{remark}

\begin{prop}
\label{prop:approx_bounded}
    Let $\cA$ be a van Hove sequence of intervals $[-r_n,R_n]$ in $\RR$. Let further be $\psi\in\Ccinf(\RR)$ be any function from Lemma~\ref{lem:psi_existence}. Then, $\{f_n\}_{n\in\NN}$ with 
    \[ 
    f_n \, = \, \delta_{A_n\cap \, \ZZ} \ast \psi
    \]
    constitutes a smooth approximate van Hove sequence to $\cA' = \bigl(\lceil -r_n \rceil, \lfloor R_n \rfloor \bigr)_{n\in\NN}$ of bounded derivatives.
\end{prop}
\begin{proof}
    First, $\{f_n\}_{n\in\NN}$ satisfies the properties of a smooth approximate van Hove sequence. 
    We chose the function $\psi$ such that for any $x\in\RR$ there exists an integer $m=m_x$ such that for all $y$ from an open neighbourhood $U_x$ of $x$, one has 
    \[ 
    \delta_{A_n\cap \, \ZZ} \ast \psi (y) \, = \, (\tau_m \psi)(y) + (\tau_{m+1} \psi)(y) +(\tau_{m+2} \psi)(y) \, .
    \]
    Therefore, for every $k$, 
    \[ 
    \bigl\| \partial^k \delta_{A_n\cap \, \ZZ} \ast \psi \bigr\|_\infty \, \leqslant \, 3\|\partial^k \psi\|_\infty  \,<\, \infty\, ,
    \]
    which is independent of $n$ and proves the claim. 
\end{proof}

Similarly, one constructs an approximate van Hove sequence to more complicated van Hove sequences. One only has to pay attention to the behaviour near non-integer endpoints.

Now, we can show that a smooth approximate van Hove sequence of this form allows for a~controlled approximation of the desired autocorrelation distribution and the autocorrelation. However, we will need one more restriction, namely that $\cA$ consists of intervals only. 

First, we will use the following estimate. 
\begin{lemma}
\label{lem:localisation}
    Let $T\in\cS'_\infty(\RR)$ and let $\{f_n\}_{n\in\NN}$ be approximative van Hove sequence such that, for all $n\in\NN$, $\supp \, (f_n) \subseteq[-1-R_n,1+R_n]$, $f_n\bigl|_{[-R_n,R_n]} \equiv 1$, and $R_{n+1} \geqslant R_n +1$. Then, for every function $\varphi \in \Ccinf(\RR)$ with $\supp \, (\varphi) \subseteq [-A,A]$, the function 
    \[
    f_n (T\ast \varphi) - (f_n T) \ast \varphi
    \]
    vanishes outside the sets $\pm[-1-R_n-A, 1+R_n+A]$. 
\end{lemma}
\begin{proof}
    For any $t$, we have 
    \begin{align*}
        \bigl( f_n (T\ast \varphi) - (f_n T) \ast \varphi \bigr)(t) \, =\, f_n(t) T(\tau_t\varphi^\dagger)  - (f_n T)(\tau_t\varphi^\dagger) \, =\, T \bigl((f_n(t) - f_n(\cdot)\bigr)\varphi (t - \, \cdot)\bigr)\, .
    \end{align*}
    If, for a fixed $t$, the argument $\bigl((f_n(t) - f_n(s)\bigr)\, \varphi (t - s)$ is zero, then the entire expression is also zero. Here, $s$ is the variable when evaluating the expression against the distribution $T$, whereas $t$ is, from this point of view, a constant. The expression can only be non-zero if the following two conditions hold.  First, as $\supp \,\varphi$ is supported by $[-A,A]$, the function $\varphi (t - s)$ is non-zero if $t\in s+ [-A,A]$. 

    If both $t,s\in [-R_n,R_n]$, then $f_n(t) - f_n(s) = 0$. The same holds if $t,s\in\RR \setminus [-R_n-1,R_n+1]$. So $f_n(t) - f_n(s) \neq 0$ if $t\in [-R_n,R_n]$ and $s\in \RR \setminus [-R_n-1,R_n+1]$, or the other way around. 

    Combining the two restrictions gives the claim.
\end{proof}

Any smooth approximate van Hove sequence of this particular form implies an additional strong property, which later allows us to provide certain estimates. In plain words, restricting a~translation-bounded tempered distribution and convolving it with a compactly supported test function is almost the same as convolving first and then taking the restriction. 

\begin{prop}
\label{prop:equibounded}
    Let $\{f_n\}_{n\in \NN}$ be a smooth approximate van Hove sequence from Proposition~\ref {prop:approx_bounded}. Then, for any $T\in\cS'_\infty(\RR)$ and for all $\varphi\in \Ccinf(\RR)$, the sequence 
    \[ 
    f_n(T\ast\varphi) - (f_nT)\ast \varphi
    \]
    is equibounded in $n$. 
\end{prop}
\begin{proof}
    Suppose that $\supp \, \varphi\subseteq[-A,A]$. We want to show that 
    \[
    \sup_{n\in\NN} \,\bigl\| f_n(T\ast\varphi) - (f_nT)\ast \varphi \bigr\|_\infty \, < \, \infty. 
    \]
    Since we assume that $T\in\cS'_\infty(\RR)$, by \cite[Prop.~2.1]{ST16}, there exists a constant $C_T>0$ and a~seminorm $\|\cdot \|_{M,N}$ on $\cS(\RR)$ which, in the case of compactly supported test functions, reduces to $\|\cdot\|_{0,M}$, such that 
    \[ 
    \|T\ast \varphi \|_{\infty} \, \leqslant \, C \|\varphi\|_{0,M} \, = \, C_T \|\partial^M \varphi\|_{\infty}\, .
    \]
    Now, as we have, for all $t\in\RR$, by definition, 
    \[ 
    \bigl(f_n(T\ast\varphi) - (f_nT)\ast \varphi\bigr)(t) \,= \, T \bigl( (f_n(t) - f_n(\cdot))\varphi(t - \cdot)\bigr)\, ,
    \]
    we immediately obtain
    \[ 
    \sup_{n\in\NN} \ts \sup_{t\in\RR} \, \bigl| f_n(T\ast\varphi) - (f_nT)\ast \varphi\bigr)(t) \bigr| \, \leqslant \, C_T \|\partial^M \varphi \|_\infty \sup_{n\in\NN} \ts \sup_{t\in \RR }  \, \bigl| T( f_n(t) - f_n(\cdot)) \bigr| \, .
    \]

    \noindent We chose our functions $f_n$ so that they can be written in the form 
    \[
    f_n(x) \, =\, \begin{cases}
        1, & x\in [-R_n,R_n], \\
        \psi(x-R_n) , & x\in (R_n,R_n+1), \\
        \psi(x+R_n), & x\in (-R_n-1,-R_n), \\
        0, & x\in \RR \setminus (-R_n-1,R_n+1). \\ 
    \end{cases}
    \]
    Therefore, we have, independently of $n$, 
    \[ 
    |f_n(t) - f_n(s)| \, \leqslant \, \sup_{(t,s)\in[-1,1]^2} |\psi(t) - \psi(s)| \, < \, C_\psi
    \]
    as $\psi(t) - \psi(s)$ is a compactly supported continuous function and the same holds for all its derivatives. 
    This then yields 
    \begin{align*}
         \sup_{n\in\NN} \ts \sup_{t\in\RR} \bigl| f_n(T\ast\varphi) - (f_nT)\ast \varphi\bigr)(t) \bigr| &\, \leqslant \, C_T \|\partial^M \varphi \|_\infty \sup_{n\in\NN} \ts \sup_{t\in \RR } \, \bigl| T( f_n(t) - f_n(\cdot)) \bigr| \\
         & \, \leqslant \, C^2_T C_{\partial^M \psi }\|\partial^M \varphi \|_\infty \, <\, \infty \, ,
    \end{align*}
    which shows the equiboundedness for any fixed function $\varphi \in \Ccinf(\RR)$. 
\end{proof}

\begin{remark}
\label{rem:extension_vH}
    The results from Lemma~\ref{lem:localisation} and Proposition~\ref{prop:equibounded} can be extended to $\RR^d$ as long as the original van Hove sequence $\cA$ consists of sets $A_n$ of sufficiently simple shapes, such as products of intervals. \exend
\end{remark}

Now, we can state the main result of this section, showing that one can, in particular cases, interpret the abstractly defined autocorrelation distribution as a volume-averaged limit of compactly supported distributions provided one works with a suitable approximate van Hove sequence of bounded derivatives. 

\begin{theorem}
    Let $T\in \cS'_\infty(\RR)$ be a translation-bounded tempered distribution and suppose that $\gamma_{\phi,T} \, = \, \lb\,  T\ast \phi, T\ast \phi \rb_\cA $ exists for all $\phi \in \cS(\RR)$, along a van Hove sequence $\cA$ consisting of intervals. 
    Let $\{f_n\}_{n\in\NN}$ be a smooth approximate van Hove sequence of the form 
    \[ 
    f_n \, = \, \delta_{A_n\,\cap\,\ZZ} \ts \ast \psi\, ,
    \]
    with $\psi$ from Lemma~\ref{lem:psi_existence}. Then, for all $\phi,\varphi \in \Ccinf(\RR)$, we have 
    \[
        \lim_{n\to \infty} \left(\myfrac{1}{\int_\RR |f_n(x)|\dd x } (f_nT) \ast \reallywidetilde{(f_nT)} (\varphi \ast \widetilde{\phi}) - \myfrac{1}{|A_n|} \int_{A_n} (T\ast \varphi)(s) \reallywidetilde{(T\ast \phi)}(s) \, \dd s \right)\, = \, 0\, .
    \]
\end{theorem}
\begin{proof}
    First, note recall that $\supp \, f_n \subseteq A_n + [-1,1]$. This implies that 
    \[ 
     \lim_{n\to \infty} \myfrac{1}{\int_\RR |f_n|(x)\dd x } (f_nT) \ast \reallywidetilde{(f_nT)} (\varphi \ast \widetilde{\phi})
    \]
    exists if and only if 
    \[ 
     \lim_{n\to \infty} \myfrac{1}{|A_n|} (f_nT) \ast \reallywidetilde{(f_nT)} (\varphi \ast \widetilde{\phi})
    \]
    exists, and they are equal. We can, therefore, replace the $\|f_n\|_1$ by $|A_n|$ in the upcoming computation. 

    Observe that 
    \[ 
    \int_{A_n} (T\ast \varphi)(s) \reallywidetilde{(T\ast \phi)}(s) \, \dd s \, = \, \bigl( \bs{1}_{A_n} (T\ast \varphi) \bigr) \ast \reallywidetilde{(T\ast \phi)} (0)\, .
    \]
    This allows us to rewrite the studied functions as follows. 
    \begin{align*}
        \int_{A_n} &(T\ast \varphi)(s) \reallywidetilde{(T\ast \phi)}(s) \, \dd s - (f_nT) \ast \reallywidetilde{(f_nT)} (\varphi \ast \widetilde{\phi}) \\
        & \, = \, \bigl( \bs{1}_{A_n} (T\ast \varphi) \bigr) \ast \reallywidetilde{(T\ast \phi)} (0) - \bigl((f_nT) \ast \varphi)\bigr) \ast \reallywidetilde{\bigl((f_nT) \ast \phi\bigr)}(0) \\[3pt]
        & \, = \, \underbrace{\bigl( \bs{1}_{A_n} (T\ast \varphi) \bigr) \ast \reallywidetilde{(T\ast \phi)} (0) - \bigl(f_n(T \ast \varphi)\bigr) \ast \reallywidetilde{(T \ast \phi)} (0)}_{=:F_1} \\
        &\, + \, \underbrace{\bigl(f_n(T \ast \varphi)\bigr) \ast \reallywidetilde{(T \ast \phi)} (0) 
        - \bigl(f_n(T \ast \varphi)\bigr) \ast \reallywidetilde{\bigl((f_nT) \ast \phi\bigr)}(0)}_{=:F_2}\\
        & \, +\, \underbrace{\bigl(f_n(T \ast \varphi)\bigr) \ast \reallywidetilde{\bigl((f_nT) \ast \phi\bigr)}(0) - \bigl((f_nT) \ast \varphi) \ast \reallywidetilde{\bigl((f_nT) \ast \phi\bigr)}(0)}_{=:F_3}
    \end{align*}
We will treat each of the three terms separately. For the term $F_1$, we obtain 
\begin{align*}
 |F_1| & \, = \, \bigl| \bigl( (\bs{1}_{A_n} - f_n) (T\ast \varphi) \bigr) \ast \reallywidetilde{(T\ast \phi)} (0) \bigr| \, \leqslant \, \| T\ast \varphi \|_{\infty} \| T\ast \phi \|_{\infty} \int_\RR \bigl| \bs{1}_{A_n}(x) - f_n(x) \bigr| \dd x  \\
 & \, \leqslant\,  \| T\ast \varphi \|_{\infty} \| T\ast \phi \|_{\infty} \bigl| \partial^{[-1,1]}A_n\bigr| \, .
\end{align*}
For the second term, we mimic the estimates we did in Lemma~\ref{lem:localisation}, and obtain the following estimate. 
\begin{align*}
|F_2| & \, = \, \Bigl| \bigl(f_n(T\ast\varphi)\bigr)\ast \reallywidetilde{\bigl(((1-f_n)T)\ast \phi\bigr)} (0) \Bigr| \, = \, \Bigl| f_n(t)(T\ast\varphi)(t) \overline{\bigl(((1-f_n)T)\ast \phi\bigr)}(t) \, \dd t \Bigr| \\
& \, \leqslant \, \| T\ast \varphi \|_{\infty} \Bigl| \int_\RR f_n(t) T \bigl((1- f_n(\cdot)) \phi(t - \cdot)\bigr) \, \dd t \Bigr|
\end{align*}
As the test function $(1- f_n(s)) \phi(t - s)\bigr)$ in variable $s$ is non-zero only for 
\[ 
t\in \bigl((\RR\setminus A_n) +[-A,A]\bigr) \cap (A_n +[-1,1]) \subseteq \partial^{[-A-1,A+1]}A_n\, ,
\]
and we assume that $\supp \, \phi \subseteq [-A,A]$, we can argue the same way as in the proof of Proposition~\ref{prop:approx_bounded} that there is a constant $c>0$ depending on $\psi$ such that 
\[ 
|F_2|  \, \leqslant \, c \| T\ast \varphi \|_{\infty} \| T\ast \phi \|_{\infty} \bigl| \partial^{[-1-A,A+1]}A_n\bigr| \, .
\]

For the term $F_3$, we have 
\begin{align*}
|F_3| & \, = \, \Bigl| \bigl(f_n(T\ast\varphi) - (f_nT)\ast \varphi\bigr)\ast \reallywidetilde{\bigl((f_nT)\ast \phi\bigr)} (0) \Bigr| \\
& \, =\, \Bigl| \int_\RR \bigl(f_n(T\ast\varphi) - (f_nT)\ast \varphi\bigr)(t) \overline{\bigl((f_nT)\ast \phi\bigr)} (t) \, \dd t \Bigr| \\
&\,\leqslant \, K \| T\ast \phi \|_{\infty} \bigl| \partial^{[-1-A,A+1]}A_n\bigr| \,. 
\end{align*}
Here, $K>0$ is a constant independent of $n$, and the last estimate follows from the equiboundedness of the sequence $\bigl(f_n(T\ast\varphi) - (f_nT)\ast \varphi\bigr)$ as shown in Proposition~\ref{prop:equibounded}, which allows us to estimate its modulus independently of $n$. The rest of the estimate uses the same trick, where we carefully analyse for which $t$ the integrand is non-zero. In this particular case, we obtain that $t$ can only be non-zero on the set 
\[ 
\Bigl(A_n \cap \bigl(\RR \setminus(A_n+[-1,1]) \bigr) + [-A,A] \Bigr)
 \cup \Bigl( \bigl(A_n+[-A,A]\bigr)\cap \bigl(\RR\setminus (A_n+[-1,1])\bigr) \Bigr) \, \subseteq \partial^{[-1-A,A+1]}A_n \, .\]

Thus, we summarise the above estimates as follows. 
\begin{align*}
    \myfrac{1}{|A_n|}&\left|\int_{A_n} (T\ast \varphi)(s) \reallywidetilde{(T\ast \phi)}(s) \, \dd s - (f_nT) \ast \reallywidetilde{(f_nT)} (\varphi \ast \widetilde{\phi})\right| \\
    &\, \leqslant \, \myfrac{1}{|A_n|} \bigl(|F_1| +|F_2| + |F_3| \bigr) \, \leqslant \, C' \myfrac{\bigl| \partial^{[-1-A,A+1]}A_n  \bigr|}{|A_n|} \, \xrightarrow{n\to \infty} \, 0 \, , 
\end{align*} \vspace*{-2mm}
which follows from the van Hove property of $(A_n)_n$ and proves the claim. 
\end{proof}

Our argument in the previous proof showed a particular type of convergence. To make things slightly clearer, we introduce the following notion. 
\begin{definition}
    Let $\mathcal{O} \subset \cS(\RR^d)$. We say that a sequence of distributions $T_n$ converges $\mathcal{O}$-weak$^\ast$ towards a distribution $T$, if, for all $\varphi \in \mathcal{O}$, 
    \[ T_n(\varphi) \, \longrightarrow \, T(\varphi)\,.\]
\end{definition}

\begin{remark}
We showed that the approximants converge $\Ccinf(\RR)$-weakly$^\ast$ towards the autocorrelation distribution. This does not (and can not) show the convergence in the sense of tempered distributions, that is, when $\mathcal{O}= \cS(\RR)$. Also, the proof does not extend directly to higher dimensions. Indeed, for higher dimensions, say $d$, one can mimic the strategy (in spite of Remark~\ref{rem:extension_vH}) and obtain weak$^\ast$ convergence with respect to the space $\Ccinf(\RR^d) \ast \Ccinf(\RR^d)$. Since the Ehrenpreis factorisation problem \cite{Yul99} states that $\Ccinf(\RR^d) \ast \Ccinf(\RR^d)\subsetneq \Ccinf(\RR^d)$ for all $d\geqslant 2$, we obtain, by the same argument, a~weaker convergence notion. This shows that establishing any type of convergence of the autocorrelation approximants is delicate. 
\exend
\end{remark}

\subsection{Almost periodicity and its implications}
\label{sec:APandImpl}

Now, we can profit from the standard theory of almost periodic functions and distinguish various notions of almost periodicity for translation-bounded tempered distributions. We mimic the approach for translation-bounded measures as outlined, for example, in \cite{ARMA, MoSt, LSS-long}. This will allow us to derive various properties for various subclasses of translation-bounded tempered distributions. 

To do that, we recall several notions of almost periodicity for functions of one variable.
\begin{definition}
    A function $f\in \Cu(\RR^d)$ is \emph{Bohr almost periodic}, if it is a uniform limit of trigonometric polynomials. Formally, for any $\varepsilon > 0$ there exists a trigonometric polynomial $P_\varepsilon$ such that 
    \[ \| f - P_\varepsilon \|_\infty \, < \, \varepsilon. \]
\end{definition}
This notion of almost periodicity goes back to Bohr \cite{Bohr}, and there are various characterisations of this property, see for example \cite[Thm.~4.3.5]{MoSt}. The space of all Bohr almost periodic functions on $\RR^d$ will be denoted $\mathrm{AP}_{\mathrm{Bohr}}(\RR^d)$.

Almost periodicity can be generalised in many ways, among them via replacing the sup-norm with a different (semi)norm. For that purpose, we define the following seminorms for locally integrable functions. 

\begin{definition}
    Let $f\in L^{p}_{\mathrm{loc}}(\RR^d)$ with $1\leqslant p < \infty$ and let $\cA$ be a van Hove sequence. 
    
    \noindent The \emph{Besicovitch $p$-seminorm} is defined by 
    \[ \|f\|_{b,p,\cA} \, := \, \limsup_{n \to \infty} \left( \myfrac{1}{|A_n|} \int_{A_n} |f(t)|^p \, \dd t \right)^{1/p} \, .\]
    \noindent The \emph{Weyl $p$-seminorm} is defined by 
    \[ \|f\|_{w,p,\cA} \, := \, \limsup_{n \to \infty} \sup_{x\in \RR^d} \left( \myfrac{1}{|A_n|} \int_{A_n + x} |f(t)|^p \, \dd t \right)^{1/p} \, .\]
\end{definition}
Clearly, we have for all functions $\|f\|_{w,p,\cA} \geq \|f\|_{b,p,\cA}$. 

With these definitions in hand, we obtain the following notions of almost periodicity, which are weaker than the Bohr almost periodicity. 

\begin{definition}
    Let $f\in\Cu(\RR^d)$. Let $\cA$ be a van Hove sequence. We say that $f$ is \emph{Besicovitch (Weyl) almost periodic}, if, for any $\varepsilon > 0$, there exists a trigonometric polynomial~$P_\varepsilon$ such that 
    \[ \| f - P_\varepsilon \|_{b,2,\cA}\, < \, \varepsilon \qquad \qquad \bigl( \| f - P_\varepsilon \|_{w,2,\cA}\, < \, \varepsilon \bigr)\,. \]
\end{definition}
We denote the corresponding spaces of all such functions by $\mathrm{AP}_{\mathrm{Bes}}(\RR^d;\cA)$ and $\mathrm{AP}_{\mathrm{Weyl}}(\RR^d)$, respectively. One can see the following implications immediately. 
\[ \mathrm{Bohr \ almost \ periodic} \, \Longrightarrow \, \mathrm{Weyl \ almost \ periodic} \, \Longrightarrow \, \mathrm{Besicovitch \ almost \ periodic} \,. \]

For all the above classes, the function space is closed under a character multiplication. Also, one can perform Fourier analysis and the notion of mean $M$ of a function is well-defined along a given van Hove sequence. Thus, the notion of \emph{Fourier--Bohr coefficient} is well -defined. Recall that for any such function $f$, its FB coefficient at $y\in\RR^d$ along van Hove sequence $\cA$ is given by 
\[ 
a_y^{\cA}(f)\, := \, M(\ee^{-2\pi\ii x\cdot y}\ts f) \, = \,\lim_{n\to\infty} \myfrac{1}{|A_n|} \int_{A_n}  \ee^{-2\pi \ii x\cdot y}  f(x)\, \dd x \, .
\]
We also recall that the stronger notion of almost periodicity one takes, the more powerful results regarding the existence and properties of FB coefficients one gains, see \cite{LSS-long} for details.

Using the standard approach, we transfer the notion of almost periodicity to translation-bounded tempered distributions, mimicking the strategy for measures. 

\begin{definition}
    Let $T\in \cS'_\infty(\RR^d)$. We say that $T$ is 
    \[ \left.
    \begin{matrix}
        \mathrm{strongly \ almost \ periodic} \\ \mathrm{Weyl \ almost \ periodic} \\ \mathrm{Besicovitch\ almost \ periodic} 
    \end{matrix} \right\} \ \mbox{if, for all} \ \varphi\in \cS(\RR^d), \ \left\{\begin{matrix}
        T\ast \varphi \in \mathrm{AP}_{\mathrm{Bohr}}(\RR^d) \, , \\  T\ast \varphi \in \mathrm{AP}_{\mathrm{Weyl}}(\RR^d) \, ,\\  T\ast \varphi \in \mathrm{AP}_{\mathrm{Bes}}(\RR^d;\cA) \, .
    \end{matrix} \right.
    \]
\end{definition}

Of course, it shall not come as a surprise that being almost periodic in any sense has implications regarding the Fourier analysis. 

\begin{lemma}
    Let $f\in \Cu(\RR^d)$. Let $\cA$ be a van Hove sequence. Then
    \begin{itemize}
        \item[(i)] If $f$ is Besicovitch almost periodic w.r.t. $\cA$, then $\lb f, f\rb_\cA$ exists. 
        \item[(ii)] If $f$ is Weyl almost periodic w.r.t. $\cA$, it is Weyl almost periodic with respect to any van Hove sequence $\cB$ and $\lb f, f\rb_\cA = \lb f,f \rb$ exists and does not depend on the choice of the van Hove sequence. 
    \end{itemize}
\end{lemma}

This implies that a diffraction measure of a Besicovitch almost periodic function exists along a van Hove sequence $\cA$. If the function is Weyl almost periodic, its diffraction measure exists for any van Hove sequence. 

The following two propositions summarise the diffraction properties of various classes of almost periodic functions. The proofs are direct applications of the corresponding claims for functions which can be found in \cite[Sec.~3.2 and 4.2]{LSS-long}. 

\begin{prop}[Besicovitch almost periodic distributions]
Let $T\in \cS'_\infty(\RR^d)$ be Besicovitch almost periodic with respect to a van Hove sequence $\cA$. Then, the diffraction measure $\sigma_T$ exists along $\cA$. Moreover, for each $y\in \RR^d$ there exists $A^{\cA}_y\in\CC$ such that the following holds. 
\begin{itemize}
    \item[(i)] For any $\varphi \in \cS(\RR^d)$, one has 
    \[ a_y^{\cA}(T\ast \varphi) \, = \, A^{\cA}_y \ts \widehat{\varphi}(y) \, .\]
    \item[(ii)] The diffraction measure $\sigma_T$ is pure point, and the consistent phase property holds, that is,
    \pushQED{\qed}
    \[ 
    \sigma_T \, = \, \sum_{y\in \RR^d} |A^{\cA}_y|^2 \delta_y \, . \qedhere
    \]
\end{itemize}
\end{prop}

\begin{prop}[Weyl almost periodic distributions]
\label{prop:weyl}
Let $T\in \cS'_\infty(\RR^d)$ be Weyl almost periodic with respect to a van Hove sequence $\cA$. Then, the diffraction measure $\sigma_T$ exists along any van Hove sequence and is independent of the choice. Moreover, for each $y\in \RR^d$ there exists $A_y\in\CC$ such that the following holds. 
\begin{itemize}
    \item[(i)] For any $\varphi \in \cS(\RR^d)$, one has 
    \[ a_y^{\cA}(T\ast \varphi) \, = \, a_y(T\ast \varphi) \, = \, A_y \ts \widehat{\varphi}(y) \, .\]
    \item[(ii)] The diffraction measure $\sigma_T$ is pure point, independent of the choice of van Hove sequence, and one has 
    \pushQED{\qed}
    \[ 
    \sigma_T \, = \, \sum_{y\in \RR^d} |A_y|^2 \delta_y \, . \qedhere
    \]
\end{itemize}
\end{prop}

We emphasise that every strongly almost periodic tempered distribution is Weyl almost periodic, so the results hold in particular for them. 

\begin{cor}
\label{cor:SAP}
    Let $T\in \cS'_\infty(\RR^d)$ be strongly almost periodic. Then, the conclusions of Proposition $\ref{prop:weyl}$ hold for $T$.
\end{cor}

Let us note that the results are consistent with, and recover,  the  known results --- if a~translation-bounded tempered distribution $T$ is additionally a translation-bounded measure, one derives the same formulas as when using the classical diffraction theory for translation-bounded measures.

\section{Application to crystalline measures}
Translation boundedness characterises the strong almost periodicity as a tempered distribution in the class of Poisson (and hence also crystalline) measures, as recalled in Theorem~\ref{thm:sappois}. Thus, we can conclude that for any translation-bounded (as tempered distribution) Poisson measure, the diffraction measure exists along all van Hove sequences, the resulting measure is independent of the choice of the van Hove sequence and is pure-point. All these properties are guaranteed by the strong almost periodicity.

To proceed even further (and to obtain the desired formula for the diffraction), we take into account the fact that we work with translation-bounded tempered distributions that are additionally measures. Here, we recall the result from \cite{MRS26}. 
\begin{lemma}[{\cite[Lemma~3.16]{MRS26}}]
\label{lem:FB}
Let $T \in \cS'(\RR^d)$ such that $\widehat{T}$ agrees with a tempered measure~$\mu$. Assume that $T*f \in \mathrm{AP}_{\mathrm{Bohr}}(\RR^d)$ for \emph{some} $f \in \cS(\RR^d)$.
Then, its FB coefficient $\mathbf{a}^{}_{y}(T*f)$ satisfies
\[
a_{y}(T*f)\, =\, \widehat{f}(y) \mu\bigl(\{y \}\bigr)
\]
for any $y\in \RR^d$ and the FB coefficients are square-summable.
\end{lemma}

To make the presentation as clear and instructive as possible, we note that for any Poisson measure $\mu \in \cS'_\infty(\RR^d)$, we have, for all $\phi\in\cS(\RR^d)$ and for all $y\in \RR^d$,
\[a_y (\gamma_{\phi,\mu}) \, = \, a_y \bigl(\lb \mu\ast\phi , \mu\ast \phi \rb\bigr) \, = \, \bigl| a_y(\mu \ast \phi) \bigr|^2 \, , \]
which follows from \cite[Prop.~3.26]{LSS24} as $\gamma_{\phi,\mu} \in \mathrm{AP}_{\mathrm{Bohr}}(\RR^d)$ by standard arguments. The square summability of $a_y(\mu \ast \phi)$ implies summability of $a_y (\gamma_{\phi,\mu})$. In particular, for any $R\geq 1$, we have 
\[ \sum_{y\in B_R(0)} \bigl|a_y (\gamma_{\phi,\mu})  \bigr| \, \leq \, \sum_{y\in \RR^d} \bigl| a_y(\mu \ast \phi) \bigr|^2  \, < \, \infty \, . \]
This allows for using Meyer's result \cite[Thm.~3.8]{Mey18} to conclude that the Fourier transform of $\gamma_{\phi,\mu}$ is an atomic measure whose coefficients are the FB coefficients of $\gamma_{\phi,\mu}$, that is, 
\[
\widehat{\gamma_{\phi,\mu}} \, = \, \sum_{s\in S} a_s (\gamma_{\phi,\mu}) \ts \delta_s \, = \, \sum_{s\in S} \bigl| a_s(\mu \ast \phi) \bigr|^2 \ts \delta_s \, ,
\]
which is consistent with our previous observations. Note that we have implicitly used Lemma~\ref{lem:FB} to restrict the summation to the support only. By Corollary~\ref{cor:SAP} and Lemma~\ref{lem:FB}, we have 
\[A_y \widehat{\varphi}(y) \, = \, A_y(T\ast \varphi) \, = \, \widehat{\mu}\bigl(\{y\}\bigr) \widehat{\varphi}(y) \, = \, b_y \widehat{\varphi}(y)\, . \]
Choosing $\widehat{\varphi}(y) \neq 0$ then gives $A_y = b_y$. Therefore, 
\[ \sigma_\mu \, = \, \sum_{s\in S } |b_s|^2 \delta_s \, .\]

This allows us to summarise the observations in the following theorem.
\begin{theorem}
\label{thm:diffraction_CM}
    Let $\mu$ be a Poisson measure that is a translation-bounded tempered distribution. Suppose that $\mu$ and its Fourier transform $\widehat{\mu}$ are of the form 
    \[ 
    \mu \, = \, \sum_{\lambda\in \varLambda} a_\lambda \ts \delta_\lambda \qquad \mbox{and} \qquad \widehat{\mu} \, = \, \sum_{s\in S} b_s \ts \delta_s \, .
    \]
    Then, its diffraction measure $\sigma_\mu$ exists for any van Hove sequence and is independent of it. It is a pure-point measure that satisfies the phase consistency property, that is, 
    \pushQED{\qed}
\begin{equation}
\label{eq:diff}
\sigma_\mu \, = \, \sum_{s\in S } |b_s|^2 \delta_s \, . \qedhere
\end{equation}
\end{theorem}

We see that this theorem provides a very simple formula for the diffraction measure and, for example, covers the earlier explicitly derived result for certain higher-dimensional Fourier quasicrystals \cite[Thm.~2.9, Sec.~10]{AMKV24}.

\begin{example}
    We briefly illustrate the result on the example above, the Guinand measure~$\tau$ from Example~\ref{ex:Guinand}. The diffraction measure $\sigma_\tau$ is pure point and reads
    \begin{align*}
    \sigma_\tau & \, = \, \sum_{n=1}^{\infty} \ts \myfrac{\bigl|\chi(n)  r^{}_{3}(n)\bigr|^2}{n} \Big( \delta^{}_{\frac{\sqrt{n}}{2}} \ts + \ts  \delta^{}_{-\frac{\sqrt{n}}{2}}\Big) \\
    & \, = \, \sum_{n\in \NN \setminus 4\NN } \ts \myfrac{| r^{}_{3}(n)|^2}{4n} \Bigl( \delta^{}_{\frac{\sqrt{n}}{2}} \ts + \ts  \delta^{}_{-\frac{\sqrt{n}}{2}}\Bigr) + \myfrac{4 | r^{}_{3}(n)|^2}{n} \Bigl( \delta^{}_{\sqrt{n}} \ts + \ts  \delta^{}_{-\sqrt{n}}\Bigr) \, = \, \myfrac{1}{4} \omega + 4 \Delta_2 \omega \, .
    \end{align*}
    Here, $\omega = \sum_{n\in \NN \setminus 4\NN } \ts \frac{| r^{}_{3}(n)|^2}{n} \Bigl( \delta^{}_{\frac{\sqrt{n}}{2}} \ts + \ts  \delta^{}_{-\frac{\sqrt{n}}{2}}\Bigr)$ and $\Delta_2$ denotes the dilation by $2$ in the sense, that $\Delta_2 \omega (f) = \omega(f\circ \Delta_2)$ and $\Delta_2(x) = 2x$. We also used one of the known symmetries of the sum-of-three-squares function, namely $r_3(4n) = r_3(n)$. 
    
    Observe that the diffraction measure is unbounded and, even more, translation-unbounded. By Proposition \ref{prop:AC_measure}, the autocorrelation of the Guinand measure $\tau$ is not a measure.  \exend 
\end{example}

By Corollary~\ref{cor:diff_measure_exists} and Theorem~\ref{thm:diffraction_CM}, the diffraction measure of a crystalline measure $\mu$ that is translation-bounded as a tempered distribution has to be a strongly tempered measure~$\sigma_\mu$. This is equivalent to $\sigma_\mu$ being slowly increasing \cite{BS23}. With that, we get a simple criterion for deciding whether or not $ \mu$ is translation bounded as a tempered distribution. 

\begin{prop}
\label{prop:criterion}
    Let $\mu$ be a Poisson measure on $\RR^d$ of the form \eqref{eq:crystalline}. If
    \[ \sum_{s\in S} |b_s|^2 \ts \delta_s \]
    is not a slowly increasing measure, then $\mu$ is not translation bounded as a tempered distribution (that is, $\mu \notin \cS'_\infty(\RR^d)$). \qed
\end{prop}

\begin{remark}[Dynamical viewpoint and extinctions]
    Crystalline measures that are translation-bounded measures are also strongly almost periodic measures. As such, they define a dynamical system in the usual way. The pure-point diffractivity is equivalent to pure-pointedness of the spectral measures (associated with the Koopman operator) on this dynamical system. This is a classical result due to Baake and Lenz \cite{BL04}. The correspondence states that the dynamical spectrum (in additive notation) is the smallest group generated by the positions of Bragg peaks. In the case of (Dirac combs supported in) regular model sets, the Bragg peaks are supported on a projection of a higher-dimensional lattice, which then constitutes the smallest additive group --- the dynamical spectrum. In the case of (non-periodic) crystalline measures, one \emph{always} has the support of the diffraction measure being a locally finite set. However, it is usually far from being an additive group. Therefore, in the terminology of the mathematical theory of diffraction, crystalline measures exhibit many \emph{extinctions}.

    This is clearer for the class of Fourier quasicrystals introduced by Kurasov and Sarnak \cite{KS20}. These measures emerge as Dirac combs supported on the zero sets of finite Dirichlet series attached to stable polynomials (see \cite{KS20, OU20}, and see \cite{AMKV24} for an extension to higher dimensions). It is quite remarkable that the support $S$ of their Fourier transform is always of the form 
    \[   S \, =\,  -L \, \cup \, \{0\} \, \cup \, L\]
    with $ L = \bigl\{ \langle \boldsymbol{\xi},\boldsymbol{m} \rangle \, : \, \boldsymbol{m} \in \ZZ^n_{\geqslant 0} \setminus \{ \boldsymbol{0} \} \bigr\}$ with vector $\boldsymbol{\xi}$ containing rationally independent positive numbers $\xi_j$. The set $L$ is always locally finite, and so is the diffraction spectrum $L_\mathrm{diff}$, which coincides with $S$ as proved. However, the dynamical spectrum $L_\mathrm{dyn}$ is a dense subset of $\RR$, 
    \[ L_{\mathrm{dyn}} \, = \, \langle L_{\mathrm{diff}} \rangle_\ZZ \, = \, \bigoplus_{j=1}^n \xi_j \ZZ \, .\]

    As the extinctions in the regular model sets are usually related to certain symmetries (see \cite[Sec.~9]{TAO} for discussion), it is a very natural question to study the symmetries (of whatever origin and nature) for crystalline measures which are responsible for the extinctions. 
    \exend

\end{remark}

At this point, the diffraction theory for a large subclass of crystalline measures is clear. In particular, for all Fourier quasicrystals (and even beyond that class). Nevertheless, our criterion (Proposition~\ref{prop:criterion}) shows that Meyer's original claim can \emph{not} be true beyond the translation-bounded class, and it remains an open question how to deal with crystalline measures that are translation-unbounded (tempered) distributions, which do exist; see \cite{Fav24c,MRS26} for explicit examples and various constructions. A promising approach could involve a suitable function space in which these exotic crystalline measures become translation-bounded. Examples of such spaces are certain modulation spaces known from the short-time Fourier transform theory \cite[Sec.~11.3]{Gro01}.

\vspace*{-2mm}
\section*{Acknowledgements}
The author thanks Christoph Richard and Nicolae Strungaru for many inspiring discussions and comments that significantly improved the manuscript. The author appreciates the hospitality of the Mathematisches Forschungsinstitut Oberwolfach, where many ideas involved in this paper were discussed during his stay in March 2026. The author was supported by MFO as the Leibniz Fellow (Project Nr 2603q), and also acknowledges support from the Deutsche Forschungsgemeinschaft (DFG, German Research Foundation), through grant MA~12254/1 (Project Nr 579756950).

\vspace*{-3mm}
{\small
\section*{AI declaration}
\vspace*{-1mm}
Apart from literature search and assistance with wording, the authors did not use any other AI capacities. The authors developed the proofs and wrote the manuscript themselves, and take full responsibility for its content.
}


\end{document}